\documentclass[sigconf, nonacm]{acmart}

\usepackage{pvldb}

\renewcommand\vldbdoi{XX.XX/XXX.XX}
\renewcommand\vldbpages{XXX-XXX}
\renewcommand\vldbavailabilityurl{}

\begin{document}
\setlength{\emergencystretch}{1.5em}

\title{Engram: Verified Shared Memory and Cost-Accounted Reuse for AI Agents}

\author{Jyoti Leeka}
\affiliation{%
  \institution{Microsoft}
  \country{United States}
}
\email{leekajyoti@gmail.com}

\begin{abstract}
AI agents repeatedly rediscover repository conventions, re-review the same
commits, rerun unchanged tests, regenerate plans, pursue known defects, and
repeat invalid evidence queries. Persistent memory can avoid this work, but
stale experience and false duplicate matches can mislead an agent, while
carrying memory through model context has measurable cost. We present
\textsc{Engram}, a shared memory, finding-matching, and verification layer for
tool-using agents. Engram stores bounded topic memories, verified query
lessons, cause-indexed plans and findings, commit/test coverage, and
provenance. It returns \texttt{existing}, \texttt{new}, or
\texttt{needs\_review} for a finding, but current evidence and the owning
workflow's duplicate search remain authoritative. Every reuse and prevented
decision is recorded with Engram's own issue, reread, and context-carry cost.

We evaluate a deployed implementation used by SQL Server engineering agents.
The frozen store contains 21,150 active memory items and 467 plan templates.
A golden replay answered three historical investigations correctly while
blocking all seven misleading draft actions. On 73 historical duplicates and
377 distinct findings, a validated learned matcher flagged 41 duplicates with
the correct item listed, merged none, and sent 138 distinct findings to
review. A separate plan replay found a cause-compatible template for 212 of
365 eligible bugs (58.1\%). Across 33 cost-complete live runs, Engram recorded
18,916.4 estimated credits of avoided work and cost 6,223.8 measured credits:
12,692.6 net credits, or 2.2\% of the counterfactual. Only nine runs were
individually net-positive. A controlled first-time two-agent run reached
11.5\% net savings. Shared memory helps when reuse is specific, verifiable,
and valuable enough to repay retrieval and review cost.
\end{abstract}

\maketitle

\vldbtopmatter

\section{Introduction}

Tool-using language-model agents can search code, execute tests, query
telemetry, and edit repositories, but most sessions begin with little durable
knowledge of what other agents already learned. The result is repeated work:
agents re-read the same files, reconstruct the same failure model, review the
same commits, rerun tests at the same build, and rediscover that a query or
plan is invalid. Retrieval-augmented generation makes non-parametric knowledge
available to a model \cite{lewis2020rag}, and reasoning-and-acting agents can
use external tools to update a trajectory \cite{yao2023react}. Neither,
however, determines which prior experience is still valid, whether it applies
to the present cause, or whether carrying it costs more than the work it
avoids.

Recent agent memory systems organize long conversations, reflections, graphs,
and evolving notes \cite{park2023generative,packer2023memgpt,wu2025longmemeval,
rasmussen2025zep,chhikara2025mem0,xu2025amem}. Production systems likewise
share repository facts across coding agents and retain incident-resolution
knowledge \cite{github2026agentmemory,microsoft2026srememory}. This creates a
systems problem beyond retrieval accuracy: \emph{experience is useful but is
not authority}. A remembered query can be syntactically plausible and still
lose rows. A prior commit review may refer to another revision. A successful
plan may share vocabulary with a new task while differing in root cause. A
correct memory can still be uneconomical if thousands of tokens are carried
through a long session.

We built \textsc{Engram}, a shared memory and checking layer for agents. Its
design rule is:

\begin{quote}
\emph{Experience proposes the check. Current evidence decides.}
\end{quote}

Engram keeps structured memories---known items, traps, verified queries,
lessons, reusable plans, file notes, and coverage records---and retrieves a
bounded subset by topic and local semantic similarity. Before an agent acts on
them, deterministic checks validate the expensive boundary: a telemetry query
before fan-out, a commit claim before build attribution, an evidence bundle
before publication, an adapted plan before execution, or a likely duplicate
before a deep investigation. Engram does not run the query, file a bug, or own
canonical finding identity. It ranks known items and may return a strong
match; the owning agent still executes the check, performs its native
duplicate search, reviews ambiguity, and obtains current evidence.

Two mechanisms target repeated engineering work. A \emph{plan cache} matches
new tasks to verified templates by structural cause---files, symbols, error
numbers, state codes, triggers, and telemetry sources---rather than wording
alone. A \emph{reuse ledger} records which commits were reviewed at which code
revision and which tests ran at which build. Both preserve provenance and
scope so an agent can reuse only the part already established.

Finally, Engram accounts for its own cost. It measures the model credits used
to issue an Engram call, read its result, carry that result through later
requests, and expose its tool schemas. Savings are recorded only when Engram
actually changes an agent's course. This prevents a common evaluation error:
reporting gross avoided work while treating memory retrieval and context as
free.

This paper makes five contributions:

\begin{itemize}
  \item We present an architecture that combines shared agent memory with
  deterministic, provenance-aware verification at query, commit, plan, and
  publication boundaries.
  \item We describe cause-indexed finding matching with explicit review,
  guarded learning, and provenance-gated duplicate savings.
  \item We describe cause-indexed plan caching and a commit/test reuse ledger
  that separate reusable experience from current task-specific evidence.
  \item We define a cost model that measures Engram's issue, reread, schema,
  and context-carry overhead and reports net rather than gross savings.
  \item We report a deployment study over SQL Server engineering agents,
  including live cost accounting, a first-time isolation run, a historical
  finding replay, a plan-cache replay, a golden replay, and explicit negative
  results.
\end{itemize}

\section{Requirements and Threat Model}
\label{sec:requirements}

\subsection{Failure Modes of Agent Memory}

Persistent memory introduces four failure classes.

\textbf{Staleness.} Code, builds, telemetry schemas, and operating procedures
change. A once-correct memory can become wrong without its text changing.
GitHub Copilot's memory design similarly verifies citations against the
current branch at use time \cite{github2026agentmemory}.

\textbf{False analogy.} Natural-language similarity can match tasks with
different causes. A plan for one error code, ownership site, or feature switch
may be actively harmful when transplanted to another.

\textbf{Evidence loss.} Production queries can return a persuasive partial
answer after table, cluster, window, or join failures. Sample-integrity
failures are well-known to invalidate online experiments
\cite{fabijan2019srm}; deployment attribution systems likewise require
rollout and time context \cite{li2020gandalf}. A memory layer must preserve
where a claim came from and what current checks it requires.

\textbf{Negative economics.} A memory may save one tool call yet cost more to
retrieve and carry through context. This is especially likely for long
briefings, low-value tasks, or sessions that never reach the remembered
decision.

\subsection{Design Requirements}

These failures yield six requirements.

\textbf{R1: shared but scoped memory.} Different agents must reuse knowledge,
but retrieval must be bounded by topic, agent, validity, and task.

\textbf{R2: experience cannot authorize action.} A memory, lesson, or plan is
a draft input. Current validation remains mandatory.

\textbf{R3: structural applicability and abstention.} Reuse must match cause
and provenance, not merely lexical or embedding similarity; uncertain finding
matches must remain reviewable rather than becoming automatic merges.

\textbf{R4: explicit coverage.} Agents must be able to ask what commits and
tests were already examined and identify what remains uncovered.

\textbf{R5: privacy and identity.} The store must avoid raw telemetry,
customer identifiers, query text with identifiers, and secrets. A shared
server must enforce agent identity.

\textbf{R6: net accounting.} The system must measure its own model-context
cost and distinguish measured cost from estimated avoided work.

\subsection{Scope}

Engram protects against accidental reuse of stale, inapplicable, incomplete,
or uneconomical experience. It does not protect a compromised host or
database, prove arbitrary code correctness, execute production queries, own a
canonical findings catalog, or replace a domain owner's duplicate and
severity policies. Its validators and matchers address known failure classes,
not a complete oracle.

\section{Architecture}
\label{sec:architecture}

\begin{figure*}[t]
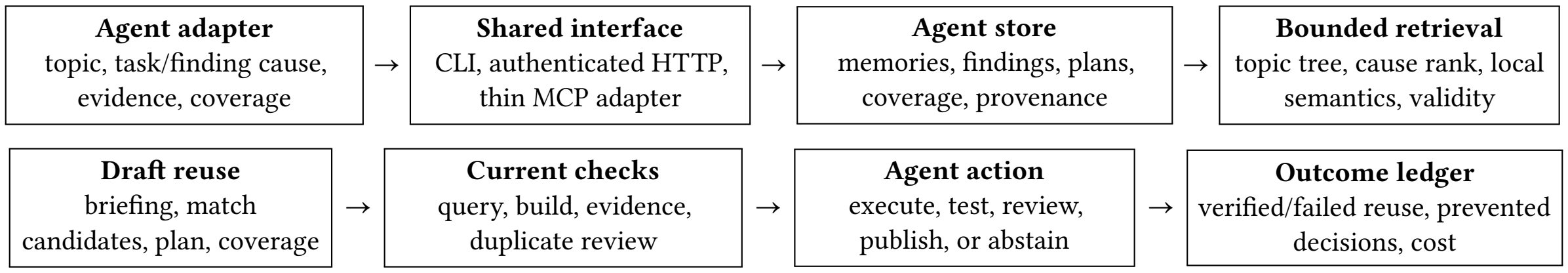

  \centering
  \small
  \setlength{\tabcolsep}{3pt}
  \begin{tabular}{c@{\hspace{0.35em}$\rightarrow$\hspace{0.35em}}c@{\hspace{0.35em}$\rightarrow$\hspace{0.35em}}c@{\hspace{0.35em}$\rightarrow$\hspace{0.35em}}c}
  \fbox{\parbox{0.19\textwidth}{\centering
    \textbf{Agent adapter}\\
    topic, task/finding cause, evidence, coverage}}
  &
  \fbox{\parbox{0.18\textwidth}{\centering
    \textbf{Shared interface}\\
    CLI, authenticated HTTP, thin MCP adapter}}
  &
  \fbox{\parbox{0.20\textwidth}{\centering
    \textbf{Agent store}\\
    memories, findings, plans, coverage, provenance}}
  &
  \fbox{\parbox{0.18\textwidth}{\centering
    \textbf{Bounded retrieval}\\
    topic tree, cause rank, local semantics, validity}}
  \end{tabular}
  \vspace{0.7em}

  \begin{tabular}{c@{\hspace{0.45em}$\rightarrow$\hspace{0.45em}}c@{\hspace{0.45em}$\rightarrow$\hspace{0.45em}}c@{\hspace{0.45em}$\rightarrow$\hspace{0.45em}}c}
  \fbox{\parbox{0.17\textwidth}{\centering
    \textbf{Draft reuse}\\
    briefing, match candidates, plan, coverage}}
  &
  \fbox{\parbox{0.19\textwidth}{\centering
    \textbf{Current checks}\\
    query, build, evidence, duplicate review}}
  &
  \fbox{\parbox{0.18\textwidth}{\centering
    \textbf{Agent action}\\
    execute, test, review, publish, or abstain}}
  &
  \fbox{\parbox{0.20\textwidth}{\centering
    \textbf{Outcome ledger}\\
    verified/failed reuse, prevented decisions, cost}}
  \end{tabular}
  \caption{\textsc{Engram}'s architecture. Retrieval supplies a bounded draft;
  current deterministic checks gate action; the outcome and both gross saving
  and measured overhead return to the store.}
  \Description{A two-row architecture diagram. Agent adapters call a shared
  interface backed by an agent store and bounded retrieval. Retrieved drafts
  pass through current checks before the agent acts, and outcomes are recorded
  in a ledger.}
  \label{fig:architecture}
\end{figure*}

Figure~\ref{fig:architecture} shows the data flow. The general core is
independent of any one agent. An integration adapter maps one agent's artifacts to
topics, cause signatures, evidence bundles, and coverage records. The same
operations are exposed through a command-line interface, an authenticated
HTTP service, and a thin stdio MCP adapter over that service.

\subsection{Store and Identity}

The default store is SQL Server LocalDB; SQLite is an offline fallback. The
shared server authenticates each agent with a bearer token and stores only the
token's SHA-256 digest. The server-derived identity overrides any agent name
sent by the client. This prevents one connected agent from writing outcomes
as another, although it does not defend against a stolen token.

The store contains seven logical memory classes (Table~\ref{tab:memory}) and a
separate finding workflow.
Items have stable identifiers, topic paths, status and validity fields,
timestamps, references, and optional cause fingerprints. Events separately
record checks, briefings, flags, reuse, usage, overhead, and decisions
prevented. Separating memory from events preserves both the current reusable
state and the audit trail that produced it.

\begin{table}[t]
  \caption{Reusable state in Engram.}
  \label{tab:memory}
  \centering
  \small
  \begin{tabular}{p{0.21\columnwidth}p{0.69\columnwidth}}
    \toprule
    Kind & Purpose and reuse key \\
    \midrule
    Known item & Prior result or externally tracked item; context for the
    agent's own duplicate check \\
    Trap & A repeated failure and its known correction; topic and signature \\
    Verified query & A checked query plus the conditions under which it is
    valid \\
    Lesson & A reusable domain rule with provenance and applicability \\
    Plan & Verified steps, required evidence, cause fingerprint, and slots \\
    Coverage & Commit/revision review or test/build execution already done \\
    File note & Bounded summary tied to a file, revision, and line range \\
    \bottomrule
  \end{tabular}
\end{table}

\subsection{Bounded Briefings}

Topics are slash-separated paths from domain to feature, such as
\texttt{sqlserver/qds/forcing}. A briefing includes applicable ancestors and
descendants but caps each section and total output. Lexical retrieval is
augmented by a local latent-semantic index built with TF--IDF and randomized
truncated SVD. No external embedding service receives memory contents.

The semantic ranker is a recall aid, not an applicability decision. The
briefing preserves item identifiers and references so the agent can inspect
the current source or evidence. This differs from injecting an unbounded
conversation history into the prompt: retrieval is typed, scoped, and
auditable.

\subsection{Cause-Indexed Finding Matching}

A finding report contains only bounded cause fields: title and summary; files
and symbols; errors, states, and codes; trigger and telemetry sources; and an
introducing change when known. The matcher combines structural overlap, title
similarity, and the local semantic space. Rare shared cause fields contribute
more; conflicting errors or codes subtract evidence. Wording alone cannot
establish a duplicate.

The result is \texttt{existing}, \texttt{new}, or
\texttt{needs\_review}. An existing result requires a strong cause and title
match; a review result presents ranked candidates and explanations. New means
only that the current store has no match. The consuming workflow compares the
candidate with current code, reproduction, telemetry, and its native
repository or work-item search. Engram never files, edits, or closes the
result.

Each reviewed match becomes a labeled pair. A local ridge-logistic model is
adopted only when leave-one-run-out validation flags more true duplicates,
merges no distinct finding, and sends no additional distinct findings to
review relative to fixed thresholds. Concurrent reports are serialized under
the store lock so two agents reporting one new cause converge on one Engram
finding.

\subsection{Adapters}

An adapter defines where expensive mistakes occur in an agent's workflow.
The deployed Regression Scout adapter, for example, constructs evidence
bundles from a candidate bug, synchronizes tester-confirmed investigations
into plan templates, asks for finding candidates before its native duplicate
search, and records commit/test coverage. Other agents can use the general
memory, finding, and plan APIs without adopting Scout's publication or
severity policies.

\section{Verified Reuse}
\label{sec:reuse}

\subsection{Evidence and Query Gates}

Engram validates at the boundary before an expensive action. A query checker
parses KQL and enforces deterministic rules for known data-loss and
interpretation traps. A commit checker verifies that a cited change belongs to
the claimed build or train and detects rollback evidence. An adapter-specific
evidence checker verifies required artifacts and probes before a finding is
trusted or published.

The validators return explicit findings rather than silently rewriting an
agent's claim. The agent must correct the query, gather a missing positive
control, revise the build attribution, explain why a finding does not apply,
or abstain. This design follows the principle of data provenance---the reason
for a result and the source location from which it came are distinct but both
necessary \cite{buneman2001provenance}.

Engram itself does not execute the query. A static check can establish that a
query has the expected structure, but only current execution can establish
that the data source exists, the window is populated, and the result supports
the claim. Similarly, a commit membership result does not prove runtime
causality.

\subsection{Cause-Indexed Plan Cache}

Experience-based agents learn from reflections or successful trajectories
\cite{shinn2023reflexion,zhao2024expel,wang2023voyager}. Engram keeps the
successful investigation as a typed template:

\begin{itemize}
  \item ordered steps with kinds such as code, telemetry, control, and repro;
  \item a structural cause signature containing files, symbols, errors,
  states, codes, trigger, and telemetry sources;
  \item slots for task-specific values;
  \item verified query and reproduction references; and
  \item evidence requirements that an adaptation must satisfy.
\end{itemize}

A lookup ranks only verified, active templates. Text similarity alone cannot
produce a hit. Conflicting structural fields reject a match; compatible
fields increase its score. The best compatible template becomes a draft with
known slots filled. Missing slots and new evidence remain the adapting agent's
responsibility.

Every adapted plan then passes the same current checks as a plan written from
scratch. The agent records whether the adaptation was verified or failed.
After at least two failures, a template retires when failures exceed verified
adaptations. Thus an initially useful plan can lose authority as the code or
task distribution changes.

Agentic Plan Caching also reuses structured plans at test time and reports
large serving-cost and latency reductions \cite{zhang2025apc}. Engram's
distinguishing choices are cause- rather than request-level matching,
mandatory evidence gates after adaptation, cross-agent outcome retirement,
and inclusion of the cache's context overhead in the deployment economics.
Unlike semantic response caches such as GPTCache \cite{bang2023gptcache}, it
never returns a prior answer as the current answer.

\subsection{Commit and Test Reuse Ledger}

Before reviewing a commit or running a test, an agent can query coverage.
Commit coverage is keyed by the commit or code revision and records the scope
of the prior review. Test coverage is keyed by the test and build. A hit
subtracts only what the earlier entry actually covered: the new agent still
reviews different call paths or runs on a different build.

This mechanism is deliberately simpler than a free-form memory. ``Commit
\texttt{x} was reviewed for ownership and error paths at revision
\texttt{y}'' is a reusable fact with a crisp invalidation key. The ledger also
exposes full provenance when the agent needs to judge whether the earlier
scope is adequate.

\subsection{Verified Query Repositories}

Verified query repositories improve text-to-SQL reliability by retrieving
human-checked question/query pairs \cite{snowflake2026vqr}, while constrained
decoding can prevent syntactically inadmissible SQL
\cite{scholak2021picard}. Engram generalizes the reuse pattern to operational
evidence: a verified query is stored with its topic, references, controls, and
lessons, then checked again before execution. It does not assume that a
previously correct query still names a current table, time window, cluster,
or build.

\section{Cost and Outcome Accounting}
\label{sec:accounting}

\subsection{What Counts as a Saving}

Engram records a saving only after it changes the agent's course:

\begin{itemize}
  \item a deterministic check prevents a wrong conclusion or published
  number;
  \item a verified query is corrected before a failed fan-out;
  \item a known defect is confirmed before the deep investigation and
  write-up; 
  \item prior commit or test coverage replaces repeated work; or
  \item a verified plan is adapted instead of planned from scratch.
\end{itemize}

Each event records the agent, run, reference, check, decision, reason, quantity,
credit basis, and provenance. Estimated credits come from the agent's measured
profile or an explicit recorded value. A memory that was retrieved but did
not change work earns no credit. A duplicate-avoidance event is credited only
if a briefing or match answer named the confirmed item before the agent found
it independently; repeats remain in the audit trail with zero credit.

\subsection{Measuring Engram's Own Cost}

For each Engram call, the system attributes:

\begin{enumerate}
  \item the share of the model request that issued the call;
  \item tokens required to read the result in the next request;
  \item cache-read cost of carrying that result in later requests; and
  \item MCP tool-schema carry for sessions that loaded Engram's tools.
\end{enumerate}

Tokens per output character are fitted from the session's own request and
tool-result records when enough observations exist; otherwise Engram uses a
bounded default. Calls that merely write the agent's own output are excluded.
This avoids charging a report or kickoff to Engram simply because its text
mentions the system.

Let $U$ be measured credits used by the runs, including Engram; $C$ measured
Engram cost; and $S$ estimated work avoided. The counterfactual without Engram
is

\[
  W = U - C + S.
\]

Net saving and net share are

\[
  N = S - C,\qquad \rho = \frac{N}{W}.
\]

This accounting is intentionally asymmetric: $U$ and $C$ are measured from
session records, while $S$ is an estimate tied to observed changes of course.
The paper reports them separately. Savings are not refunds and do not imply
that a provider billed fewer credits.

\section{Evaluation}
\label{sec:evaluation}

\subsection{Research Questions}

We ask:

\begin{description}
  \item[RQ1:] Do the verification gates block known misleading actions?
  \item[RQ2:] Can cause-indexed matching surface known defects without false
  merges, and how much reusable engineering work is available?
  \item[RQ3:] Does reuse remain beneficial after Engram's own measured cost?
  \item[RQ4:] Under what conditions does memory help or hurt?
\end{description}

\subsection{Method and Reproducibility}

The evaluation snapshot was generated on 2026-12-24. A
reproducible extraction script reads aggregate records from the agent store
and Regression Scout run artifacts, reruns the golden evaluation and complete
test suite, replays duplicate matching and plan lookup, and writes JSON plus
the test log. The source-tree digest is recorded in the artifact. It contains
no telemetry rows, query text,
customer or server names, or credentials.

The deployment workload consists of SQL Server engineering agents that inspect
code, production evidence, commits, and executable reproductions. This is a
real, evolving workload rather than a balanced benchmark. We therefore report
five complementary views: a golden replay, a historical duplicate replay,
live runs, a first-time isolation run, and a historical plan-cache replay.

Thirty-five live runs recorded model usage. Two had no overhead record and
also recorded no savings; they used 152.0 credits in total and are excluded
from net-cost claims. The remaining 33 runs form the complete cohort. The
live-store snapshot supersedes an earlier 16-run README snapshot; the two are
not combined.

\begin{table}[t]
  \caption{Frozen implementation and verification snapshot.}
  \label{tab:implementation}
  \centering
  \begin{tabular}{lr}
    \toprule
    Metric & Value \\
    \midrule
    Active memory items & 21,150 \\
    \quad known items & 9,987 \\
    \quad coverage records & 7,904 \\
    \quad file notes & 2,748 \\
    \quad plans / traps & 467 / 44 \\
    Active / retired plan templates & 466 / 1 \\
    Test suite & 282 passed, 1 skipped \\
    Golden questions answered & 3 / 3 \\
    Misleading drafts proposed / executed & 7 / 0 \\
    \bottomrule
  \end{tabular}
\end{table}

\subsection{RQ1: Verification Gates}

The golden evaluation replays three confirmed investigations whose final
truth is known. The score covers verification status, root cause, verdicts,
evidence coverage, known traps, commit claims when applicable, known-item
context, and the extracted lesson. Engram scored 1.000 on all three episodes.
The agent proposed seven misleading draft actions; validators blocked all
seven before execution.

This is evidence that the implemented gates catch these known failure modes,
not a general false-positive or false-negative rate. Three episodes are too
small to characterize arbitrary queries, repositories, or model behaviors.
The full implementation suite passed 282 tests; one optional clean-instance
test was skipped.

\subsection{RQ2: Cause Matching and Reuse Opportunity}

We replayed Scout findings in creation order against 679 Scout bugs and 7,464
externally tracked items. Of 73 findings later closed as duplicates, four
targets had never been fetched and were therefore unavailable. Fixed ranking
put the right item first for 30 and in the top five for 47. Its conservative
thresholds automatically merged none; 31 duplicates and 138 of 377 distinct
findings were sent to review.

Table~\ref{tab:dedupe} reports the learned result. Leave-one-run-out
validation increased correctly flagged duplicates from 31 to 41 without a
wrong merge or additional distinct review. Local semantic matching added two
flags over the structural/textual ablation and found one target unavailable
to lexical retrieval. After adding 18 explicit agent/person reviews, the
adopted model flagged 45 of 77 duplicates, again with zero merges, while
sending 145 of 391 distinct findings to review. Thus the matcher improves
recall but deliberately spends review effort rather than claiming unsafe
identity.

\begin{table}[t]
  \caption{Historical duplicate replay. A flag is an
  \texttt{existing} or \texttt{needs\_review} answer with the correct item
  listed.}
  \label{tab:dedupe}
  \centering
  \begin{tabular}{lrr}
    \toprule
    Metric & Fixed & Learned \\
    \midrule
    Duplicate findings & 73 & 73 \\
    Correct item first & 30 & 34 \\
    Correct item in top five & 47 & 50 \\
    Correct duplicates flagged & 31 & 41 \\
    Distinct findings & 377 & 377 \\
    Distinct sent to review & 138 & 138 \\
    Wrong automatic merges & 0 & 0 \\
    \bottomrule
  \end{tabular}
\end{table}

The live complete cohort records five decision-prevention events, 12
duplicate-avoidance events, and 76 reuse events. Eleven duplicate events pass
the provenance gate; one repeated item remains zero-credit.
Table~\ref{tab:savings} attributes the estimated avoided work. Confirmed
duplicates dominate, followed by evidence checks and test reuse.

\begin{table}[t]
  \caption{Estimated avoided work in the 33 cost-complete live runs.}
  \label{tab:savings}
  \centering
  \begin{tabular}{lr}
    \toprule
    Capability & Credits saved \\
    \midrule
    Known duplicates avoided & 10,325.0 \\
    Evidence and query checks & 5,977.5 \\
    Test cases already run & 1,769.8 \\
    Commits already reviewed & 423.7 \\
    Lane plans & 420.4 \\
    \midrule
    Total & 18,916.4 \\
    \bottomrule
  \end{tabular}
\end{table}

We separately replayed every tester-confirmed Scout bug in creation order.
For each bug, the lookup pool contained only plans confirmed before that bug
was filed. Of 382 confirmed bugs, 365 had at least one earlier plan to query.
Engram found a cause-compatible hit for 212 (58.1\%); 156 hits were in the
same feature lane. The matched plans contained 518 telemetry-query references
and 181 reproductions that could have been adapted.

This replay is an upper bound. It uses each bug's final report, which contains
more cause information than a hunter has at candidate time. It measures
availability of reusable structure, not credits actually saved. The live
ledger credits a plan only after an agent records a verified adaptation.

\subsection{RQ3: Net Savings}

Table~\ref{tab:net} reports measured usage and overhead. Across the 33
cost-complete runs, agents used 556,118.9 credits. Engram recorded 18,916.4
estimated credits of avoided work and cost 6,223.8 measured credits. Net
saving was therefore 12,692.6 credits, 2.2\% of the 568,811.5-credit
counterfactual without Engram. Gross saving before overhead was 3.3\%.

\begin{table}[t]
  \caption{Net-cost evaluation. Credits used and Engram cost are measured;
  avoided work is estimated from recorded changes of course.}
  \label{tab:net}
  \centering
  \begin{tabular}{lrr}
    \toprule
    Metric & Live cohort & First-time run \\
    \midrule
    Runs & 33 & 2 \\
    Credits used $U$ & 556,118.9 & 5,603.5 \\
    Credits saved $S$ & 18,916.4 & 1,011.7 \\
    Engram cost $C$ & 6,223.8 & 286.3 \\
    Net $N$ & 12,692.6 & 725.4 \\
    Gross share & 3.3\% & 16.0\% \\
    Net share $\rho$ & 2.2\% & 11.5\% \\
    \bottomrule
  \end{tabular}
\end{table}

Aggregate positivity hides substantial variance. Only nine of the 33 runs
were individually net-positive; 24 were negative. Median per-run net was
$-51.0$ credits, with a range from $-515.1$ to $11,677.7$. A few expensive
duplicate avoidances and prevented decisions outweighed many low-value
briefings and checks. This is the central negative result: a shared memory
system can be useful overall while being wasteful on most invocations.

\subsection{RQ4: First-Time Isolation}

We ran two independent bug-finding agents on the same feature and build in a
first-time configuration. They could not open earlier run notes, bugs, session
files, gap specifications, or tests; feature ontologies and code knowledge
remained available. Engram was their only memory of prior hunts. Tool-call
logs were audited for cross-run reads, with one subagent limitation recorded
in the artifact.

The reuse ledger replaced 33 commit reviews for one agent, valued and capped
by a recent comparable hunt, and carried 63 prior test cases for the other
while charging the upkeep needed to inspect them. Engram also named one
confirmed duplicate before the agent's native search, valued at 90 credits
after the work already spent. The joint run saved an estimated 1,011.7
credits and cost 286.3, for a 725.4-credit net saving, or 11.5\% of the
counterfactual. Plan caching earned no credit because adapting the plan cost
more than planning from scratch.

This result isolates reuse more strongly than the broad deployment but remains
a single two-agent run rather than a randomized experiment. It supports the
mechanism---specific commit and test reuse can repay memory overhead---not a
general 11.5\% expectation.

\subsection{Interpretation}

The four views expose different properties. The golden replay tests known
safety failures. The historical replay measures whether reusable plans
existed. The live cohort measures realized outcomes and cost. The first-time
run removes access to earlier artifacts. Agreement among them is partial:
plan structure is widely available, but the live plan cache saved only 420.4
credits; finding matching produced the largest gross saving but recovered
only 56.2\% of historical duplicates and created substantial review work; the
reuse ledger was more reliably valuable; and broad briefing overhead
frequently exceeded savings.

These results suggest three deployment rules. First, ask Engram immediately
before an expensive decision, not at every conversational turn. Second, prefer
small records with exact invalidation keys over long narrative briefings.
Third, gate retrieval by expected work: a memory worth less than its likely
context carry should remain in the store.

\section{Related Work}
\label{sec:related}

\subsection{Long-Term Agent Memory}

RAG combines parametric models with retrieved non-parametric memory
\cite{lewis2020rag}. Generative Agents retrieve experiences by relevance,
recency, and importance and synthesize reflections
\cite{park2023generative}. MemGPT manages hierarchical memory tiers
\cite{packer2023memgpt}; LongMemEval evaluates extraction, cross-session and
temporal reasoning, updates, and abstention \cite{wu2025longmemeval}. Zep uses
a temporal knowledge graph \cite{rasmussen2025zep}; Mem0 extracts and
consolidates salient conversational memory \cite{chhikara2025mem0}; and A-MEM
builds dynamically linked, evolving notes \cite{xu2025amem}.

Engram is complementary. It is not optimized for conversational recall or
personalization. Its records represent engineering evidence, reusable work,
and failure traps, with explicit current-state checks and cost accounting.
Deployed GitHub Copilot memory verifies code citations just in time
\cite{github2026agentmemory}, and Azure SRE Agent combines past incidents,
user memories, and cited documents \cite{microsoft2026srememory}. Engram adds
cause-indexed plans, a build-aware reuse ledger, domain validators, and a
ledger of measured overhead and estimated avoided work.

\subsection{Learning from Agent Experience}

Reflexion stores verbal feedback for later trials
\cite{shinn2023reflexion}; ExpeL extracts reusable insights and experiences
\cite{zhao2024expel}; and Voyager accumulates executable skills with
self-verification \cite{wang2023voyager}. Agentic Plan Caching extracts,
matches, and adapts structured plans \cite{zhang2025apc}. Engram shares the
premise that non-parametric experience can improve future agents. It differs
by refusing to treat a successful trajectory as current evidence, matching on
structural cause, retiring failed adaptations, and charging every retrieved
artifact for its measured context cost.

\subsection{Duplicate Bug Report Retrieval}

Duplicate-report systems have combined natural-language similarity with
execution traces \cite{wang2008duplicate}, discriminative textual features
\cite{sun2010duplicate}, and information retrieval with topic models
\cite{nguyen2012duplicate}. These systems rank candidate reports for a
triager. Engram follows that retrieval-first pattern but operates across
multiple agent workflows and adds structural cause fields, explicit
\texttt{needs\_review} abstention, guarded learning, and cost/provenance
accounting. Its target is not only retrieval accuracy: a claimed saving must
show that Engram named the confirmed item before the agent's independent
search.

\subsection{External Verification and Agent Evaluation}

CRITIC uses tools to critique and revise model outputs
\cite{gou2024critic}; PICARD constrains invalid formal-language generation
\cite{scholak2021picard}; and verified query repositories retrieve trusted SQL
examples \cite{snowflake2026vqr}. Engram applies deterministic checks before
execution or publication rather than relying on self-critique alone.

AgentBench evaluates agents across interactive environments
\cite{liu2024agentbench}, while SWE-bench evaluates real software-engineering
issue resolution \cite{jimenez2024swebench}. These benchmarks primarily score
task completion. Engram's evaluation instead asks whether a deployed
cross-agent subsystem prevents wrong decisions, avoids repeated work, and
remains beneficial after its own overhead. The approaches are complementary:
a controlled follow-up should add Engram variants to standardized agent tasks.

\section{Limitations, Ethics, and Availability}

The evaluation is observational and concentrated in one organization's SQL
Server engineering workflows. The live cohort is not randomized, agents and
tasks differ, and savings use a calibrated estimate of avoided work. A small
number of high-value events dominate the aggregate. The golden set has only
three episodes, and both historical matching replays use final reports with
more complete cause fields than a hunter may have initially. The duplicate
matcher avoids wrong automatic merges in this history but sends over one
third of distinct findings to review; that burden and its zero observed merge
errors may not transfer to another domain. Model, tool, and product changes
may alter both costs and behavior.

The first-time run removes earlier artifacts but retains domain ontologies and
code knowledge; it therefore isolates prior-hunt memory rather than all prior
knowledge. One subagent's file reads were not observable in the app log. The
result should be replicated across features, models, and randomized memory
conditions.

Engram stores titles, identifiers, aggregates, provenance, and structured
lessons. Its operating policy prohibits raw telemetry rows, customer and
server names, query text with identifiers, and credentials. A shared service
authenticates agents, but authorized agents can still store an incorrect item;
the current-evidence gate is therefore required even for authenticated data.

The full deployment cannot be public because it depends on proprietary source,
access-controlled telemetry, and internal run records. The paper directory
contains the source, verified bibliography, aggregate evaluation JSON, full
plan-cache and golden-replay summaries, test log, and extraction script.
Before submission, the releasable subset must be placed in an archival
repository or handled through the venue's approved artifact exception.

\section{Conclusion}

\textsc{Engram} treats cross-agent memory as a verification and economics
problem, not only a retrieval problem. It stores reusable engineering
experience, ranks findings and plans by cause, tracks commit and test
coverage, and gates expensive actions on current evidence. It also measures
the cost of issuing, reading, reviewing, and carrying its own results.

The deployment results are deliberately mixed. Engram blocked all seven
misleading actions in a small golden replay, flagged 56.2\% of historical
duplicates without a wrong automatic merge, exposed a prior plan for 58.1\%
of eligible confirmed bugs, and produced positive aggregate and first-time
net savings. Yet 24 of 33 live runs were individually net-negative, and the
duplicate recall required substantial review. The lesson is not that agents
should remember everything or trust every match. They should retrieve
specific, provenance-rich experience immediately before expensive work, then
let current evidence decide.

\bibliographystyle{ACM-Reference-Format}
\bibliography{references}

\end{document}